\pdfoutput=1
\documentclass[journal, 12pt, draftclsnofoot, onecolumn]{IEEEtran}
\usepackage{amsmath,amsfonts,amssymb}
\usepackage{algorithmic}
\usepackage{algorithm}
\usepackage{array}
\usepackage{multirow}
\usepackage{caption}
\usepackage[caption=false,font=normalsize]{subfig}
\usepackage{textcomp}
\usepackage{stfloats}
\usepackage{url}
\usepackage{verbatim}
\usepackage{graphicx}
\usepackage{float}
\usepackage{placeins}
\usepackage{tikz}
\usetikzlibrary{arrows.meta,positioning,fit,backgrounds}
\usepackage{cite}

\begin{document}

\title{In-Context Calibration of AI-Generated Radio Maps from Sparse Measurements}

\author{
	Zhicheng Qiu,~\IEEEmembership{Graduate Student Member, IEEE,}
	Ruisi He,~\IEEEmembership{Senior Member, IEEE,}
	Petar Popovski,~\IEEEmembership{Fellow, IEEE,}
	and Osvaldo Simeone,~\IEEEmembership{Fellow, IEEE}
\thanks{The work of Z. Qiu was supported by the China Scholarship Council under Grant 202507090073. The work of O. Simeone was supported by an Open Fellowship of the EPSRC (EP/W024101/1), by the EPSRC (EP/X011852/1), and by the European Union (ERC, CONTRACT, 101198347). Views and opinions expressed are however those of the authors only and do not necessarily reflect those of the European Union or the European Research Council Executive Agency. Neither the European Union nor the granting authority can be held responsible for them. \textit{(Corresponding author: R. He.)}}
\thanks{Zhicheng Qiu and Ruisi He are with the School of Electronics and Information Engineering, Beijing Jiaotong University, Beijing 100044, China (e-mail: zhichengqiu@bjtu.edu.cn; ruisi.he@bjtu.edu.cn).}
\thanks{Petar Popovski is with the Department of Electronic Systems, Aalborg University, 9220 Aalborg, Denmark (e-mail: petarp@es.aau.dk).}
\thanks{Osvaldo Simeone is with the Institute for Intelligent Networked Systems, Northeastern University London, E1 8PH London, U.K. and also with the Connectivity Section, Department of Electronic Systems, Aalborg University, 9220 Aalborg, Denmark (e-mail: o.simeone@northeastern.edu).}}

\markboth{}{}

\maketitle

\begin{abstract}
Radio maps support coverage planning and real-time network operation. While ray tracing yields site-specific radio maps at a high computational cost, learned models of ray tracing generate a radio map from environmental input in milliseconds. However, since they are typically trained on simulated data, such models inherit the simulation-to-reality bias of the ray tracer. Field measurements show that this bias is not a constant offset, as assumed in prior art, but a spatially correlated field. This paper therefore presents ICC-AIRMap, a location-aware, in-context calibration (ICC) scheme that corrects AI-generated radio maps from a few field measurements. Two realizations are developed: ICC-AIRMap-GP models the residual as a location-dependent Gaussian-process (GP) field, and ICC-AIRMap-CA applies cross-attention (CA) to the measurements as context tokens, learning the correction across deployments. The proposed methods are evaluated on a large-scale ray-traced dataset and a field-measurement campaign. On held-out data, both calibrations improve on the global affine correction with complementary strengths: ICC-AIRMap-GP reduces the interpolation error by up to $47\%$ on a campus and $54\%$ in an urban canyon, while ICC-AIRMap-CA attains the lowest extrapolation error on the campus at most measurement budgets, with prediction intervals at their nominal coverage. ICC-AIRMap-CA calibrates a map in less than $60$~ms, up to $21$ times faster than ICC-AIRMap-GP. A prior generated at $5.9$~GHz is further calibrated across eight carriers between $690$~MHz and $5.9$~GHz without regeneration or retraining.
\end{abstract}


\section{Introduction}\label{sec:intro}
With the denser deployments and higher carrier frequencies, sixth-generation (6G) networks are expected to operate in an increasingly data-driven, environment-aware manner, adapting to the propagation conditions of each site rather than to average statistics~\cite{wang6g}. Knowledge of how the radio channel behaves across space is therefore essential~\cite{ckm}. A radio map describes the spatial distribution of large-scale channel quantities, such as path gain, over a geographic area, providing useful contextual information on local propagation conditions~\cite{rem}. Applications of radio maps range from coverage planning and interference management to beam selection and resource allocation~\cite{ckm, kriging_rem}.

A number of these applications require the radio map to be embedded in a real-time, closed-loop system at the edge~\cite{digitaltwin, zemen}. Accordingly, the radio map must be accurate at the specific site, reflecting the local geometry. It must also be queried and updated with low latency as conditions change, using the limited computing resources available at the edge. However, producing a site-specific radio map that is both accurate and fast is difficult. In particular, ray tracing computes the map deterministically from the three-dimensional (3D) geometry and reaches high site-specific accuracy~\cite{fuschini}, but it may be computationally prohibitive for edge deployment and depends on detailed material and antenna descriptions~\cite{he2018design}.

Learning-based models remove this bottleneck: once trained, a neural network predicts an entire radio map in a single forward pass~\cite{radiounet}. However, such neural models are typically trained on ray-traced data, and thus they reproduce the assumptions and errors of the simulator~\cite{airmap}. The discrepancy between the simulated and the measured field, known as the simulation-to-reality gap~\cite{ruah2026bridge}, persists no matter how closely the model fits the simulation, and it has to be corrected before the predicted maps can be relied upon in deployment.

A small set of field measurements is often available from the current deployment. Prior work~\cite{kanhere, hoydis_diffrt, ruah2024calibrating, romero2022radio} has thus investigated the use of such location-specific data to calibrate the radio map prediction~\cite{residualkriging, airmap}. Specifically, reference~\cite{airmap} used real data to determine a global correction, adjusting the overall scale and offset of the map. This approach can only remove the area-averaged part of the discrepancy between radio map and real measurements. However, this gap is not generally uniform across space: its sources, namely material mismatch, unmodeled clutter and vegetation, and geometric error, are tied to the local environment and generally vary smoothly from one location to another. 

\begin{figure}[htbp]
\centering
\includegraphics[width=0.6\linewidth]{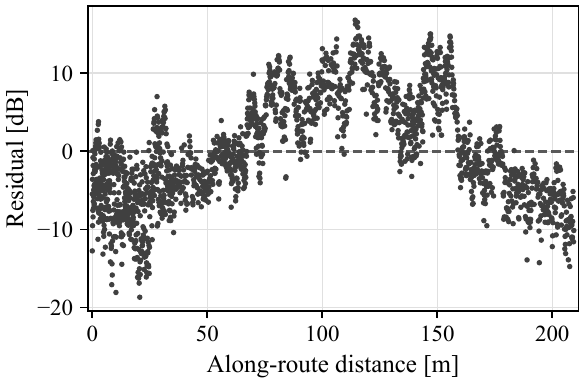}
\caption{Difference (in dB) between the radio map produced using AIRMap~\cite{airmap} and a measured radio map along a route in an urban scenario (see Section~\ref{sec:dataset} for details). The residual, computed after the global affine correction applied by AIRMap, is seen to vary smoothly across space.}
\label{fig:intro_gap}
\end{figure}

As an example, Figure~\ref{fig:intro_gap} shows the discrepancy between the radio map produced by the AIRMap method~\cite{airmap}, which applies a global affine correction, and a measured power profile along a given route in an urban scenario (see Section~\ref{sec:dataset} for details on the measurement campaign). The residual is observed to span more than $20$~dB, and to change sign along the route, indicating substantial location-dependent mismatch. A single affine correction is thus insufficient, motivating the spatially varying calibration schemes based on measurements investigated in this work.

\subsection{Related Works}\label{subsec:related}
Radio maps, also called radio environment maps~\cite{rem}, can be constructed in ways falling broadly into three groups. Interpolation-based methods build the map directly from sparse measurements, and their accuracy therefore depends on the density of the measurements~\cite{kriging_rem}. Empirical and statistical models describe the channel through closed-form expressions fitted to measurements or standardized scenarios~\cite{phillips, tr38901}. They are efficient but site-agnostic, and cannot reproduce the effects of a specific geometry. Deterministic methods, e.g., ray tracing, compute the map from the 3D environment and attain high site-specific accuracy~\cite{fuschini, sionna}. However, this comes at the price of heavy computational load that may not be suitable for edge deployments, while also relying on detailed material and geometric information.

Learning-based methods pursue the accuracy of ray tracing at a far lower inference cost. Conventional machine learning, such as random forests, support vector machines, and gradient boosting, regresses path loss from hand-crafted features~\cite{seretis}. Convolutional neural networks (CNNs) remove the need for such features by operating on environmental images, including distance maps, building-height maps, and satellite images~\cite{imai, thrane, qiu2024}, whose granularity affects accuracy in a non-monotonic way~\cite{qiu2025}. A further step predicts an entire radio map in a single forward pass. U-Net backbones such as RadioUNet~\cite{radiounet} and PMNet~\cite{pmnet, leemolisch} regress path loss maps, while related models target mmWave fading~\cite{ratnam}, indoor propagation~\cite{bakirtzis}, and urban-canyon path loss~\cite{gupta}. More recent work adopts generative diffusion models~\cite{radiodiff} and transformers~\cite{radioformer} to improve fidelity under sparse inputs. These predictors are fast and accurate, but they are trained, and largely evaluated,
against ray-traced or otherwise simulated data, so their output carries the bias of the simulator.

Narrowing the gap between simulation and reality has been approached from several directions. The ray tracer itself can be calibrated by tuning its material and geometry parameters against measurements~\cite{kanhere}, including through differentiable ray tracing~\cite{hoydis_diffrt}, but such calibration is typically confined to small indoor or single-site scenarios and does not scale to large outdoor areas. Kriging and Gaussian-process (GP) models interpolate measurements directly~\cite{residualkriging}, but they construct the map from measurements alone and therefore still require dense sampling to cover an area. Closer to this work, reference~\cite{abouamer2025prediction} predicts a low quantile of the channel power with a GP trained on measurements at a few locations. The GP input combines the location with the received-power distribution that ray tracing computes in a digital twin whose material parameters are not calibrated, and the predictive distribution sets the transmission rate under a reliability constraint. Sparse measurements can also be combined with a pretrained generative prior at deployment time: RadioTrace embeds transmitter-location refinement in the reverse diffusion process and reconstructs the radio map and the unknown transmitter coordinates jointly~\cite{yang2026radiotrace}. Note that the task in~\cite{yang2026radiotrace} is to recover a radio map from incomplete observations, whereas here a map is already available and the measurements serve to correct its mismatch using deployment-specific data.

For learning-based radio maps, the approach most closely related to this work calibrates the predictor with field measurements, either by fine-tuning the network or by applying a global affine transformation to its output~\cite{airmap}. Fine-tuning needs enough measurements to adapt the network without overfitting or degrading its generalization, whereas a global affine transformation corrects only the overall scale and offset and cannot represent a discrepancy that varies across the deployment area. 

Separately, in-context learning, by which a trained model adapts to a new task from examples supplied at inference
time~\cite{brown2020language, garg2022can}, has recently been investigated for wireless systems targeting receiver adaptation, multi-task modeling~\cite{zecchin2026context, wen2026icwlm}, and indoor radio map estimation~\cite{peng2026collaborative}, but it has not been applied to the measurement-driven calibration of radio maps. 

Cross-attention provides a mechanism for conditioning predictions on context examples~\cite{vaswani2017attention}. It forms an output at a query position as a weighted sum of context values, with weights determined by the similarity between the query and the context keys, for a context set of arbitrary size and ordering. In wireless communications, attention-based models have been applied to channel estimation~\cite{luan2023channelformer}, semantic communications~\cite{xie2021deep}, \cite{wu2024transformer}, and channel-state-information compression and feedback~\cite{cui2022transnet}. The softmax weights can be interpreted as a normalized similarity kernel between the query and the context elements~\cite{tsai2019transformer}. Attentive neural processes use cross-attention to output a Gaussian predictive distribution at each query conditioned on context points~\cite{kim2019attentive}.

\subsection{Contributions}\label{subsec:contrib}
This paper presents ICC-AIRMap, a location-aware, in-context calibration (ICC) scheme for AI-generated radio maps that corrects them toward sparse field measurements. The overall workflow is outlined in Figure~\ref{fig:overview}, and the contributions are summarized as follows:

\begin{figure}[htbp]
\centering
\includegraphics[width=\linewidth]{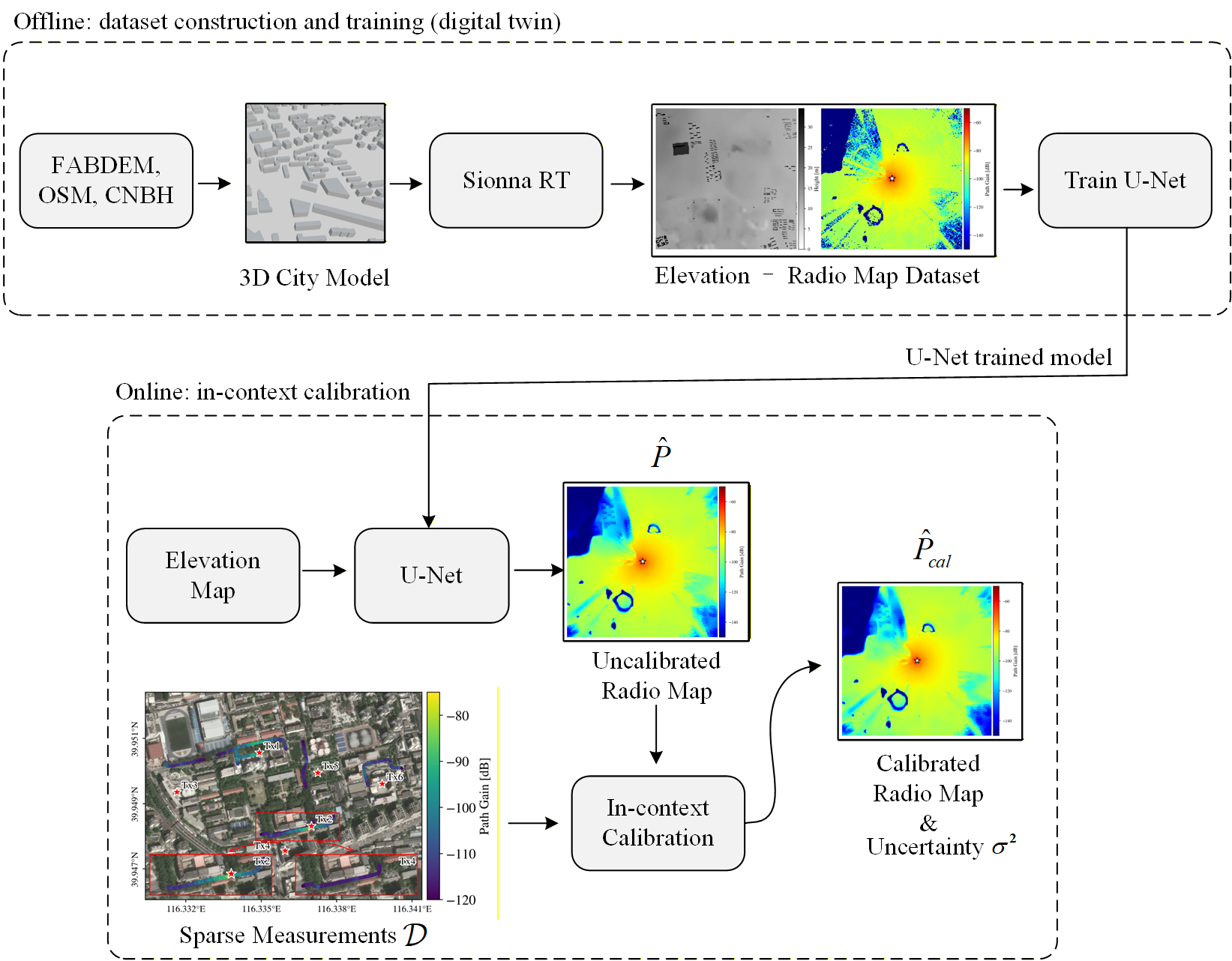}
\caption{Overall workflow of ICC-AIRMap. Offline, a 3D city model is ray traced in Sionna RT~\cite{sionna} to build an elevation--path-gain dataset, on which the AIRMap U-Net~\cite{airmap} is trained. Online, the deployed model turns an elevation map into an uncalibrated radio map $\widehat{P}$, which the in-context calibration corrects from the sparse measurements $\mathcal{D}$ into a calibrated map $\widehat{P}_{\mathrm{cal}}$ with a per-pixel uncertainty $\sigma^{2}$.}
\label{fig:overview}
\end{figure}

\begin{itemize}
\item We develop a location-aware calibration scheme, ICC-AIRMap-GP, that represents the prediction-to-measurement residual as a GP fit using deployment-specific in-context measurements. ICC-AIRMap-GP provides, together with the corrected map, a per-pixel predictive uncertainty measure.
\item We introduce an alternative, parametric, in-context calibration scheme, ICC-AIRMap-CA, in which a cross-attention (CA) mechanism~\cite{bahdanau2014neural, vaswani2017attention}, operating on the measurements as context, outputs spatial corrections to the radio map, along with a per-pixel uncertainty measure. Unlike ICC-AIRMap-GP, ICC-AIRMap-CA can leverage data from multiple deployments, learning how to effectively correct radio maps by leveraging similarities across related deployments.
\item We generate a large-scale ray-traced dataset and carry out a measurement campaign covering a campus scenario and an urban-canyon scenario for evaluation. On held-out data, both proposed calibration schemes improve on ICC-AIRMap~\cite{airmap}, with complementary strengths. ICC-AIRMap-GP reduces the interpolation error by up to $47\%$ on the campus and $54\%$ in the urban canyon scenario when measurements are dense, whereas ICC-AIRMap-CA attains the lowest extrapolation error on the campus at most measurement budgets, together with prediction intervals that reach their nominal coverage, demonstrating the advantages of leveraging data from multiple deployments. ICC-AIRMap-CA also calibrates a map in less than $60$~ms, up to $21$ times faster than ICC-AIRMap-GP. We also investigate generalization across carrier frequency, showcasing the flexibility of the proposed calibration strategies.
\end{itemize}

\subsection{Paper Organization}\label{subsec:org}
The remainder of this paper is organized as follows. Section~\ref{sec:sysmodel} formulates the calibration problem and reviews AIRMap. Section~\ref{sec:proposed} presents the proposed location-aware in-context calibration. Section~\ref{sec:dataset} describes the dataset and the measurement campaign. Section~\ref{sec:results} reports the results, and Section~\ref{sec:conclusion} concludes the paper.

\section{Problem Formulation and Background}\label{sec:sysmodel}

This section presents the problem addressed in this paper. To this end, we first review AIRMap~\cite{airmap}, a neural network model that generates a radio map from an input elevation map. AIRMap is trained using synthetic data, with a location-independent calibration step based on limited real data. Our goal in this work is to explore location-specific calibration mechanisms to better address the sim-to-real gap caused by the use of synthetic training data (see Figure~\ref{fig:intro_gap}).

\subsection{Radio Map from Elevation Map}\label{subsec:radiomap}
Consider a geographic region $\mathcal{A}\subset\mathbb{R}^{2}$ served by a
single transmitter (Tx) at location $\mathbf{x}_{\mathrm{Tx}}\in\mathcal{A}$. The
large-scale behavior of the link between the Tx and a receiver (Rx) at position
$\mathbf{x}\in\mathcal{A}$ is summarized by the path gain, which is obtained from
the channel impulse response (CIR). For an Rx at position $\mathbf{x}$, the CIR,
as a function of the time lag $\tau$, is given by the sum
\begin{equation}\label{eq:cir}
  h(\tau;\mathbf{x}) = \sum_{i=1}^{L} h_i\,a_i(\mathbf{x})\,
  \delta\!\big(\tau-\tau_i(\mathbf{x})\big),
\end{equation}
where $L$ is the number of resolvable paths, $h_i$ represents a normalized
small-scale fading coefficient, while $a_i(\mathbf{x})$ and $\tau_i(\mathbf{x})$ denote
the complex amplitude and delay of the $i$-th path. After small-scale fading is
averaged out, the path gain aggregates the energy of all paths, yielding the
function
\begin{equation}\label{eq:pathgain}
	P(\mathbf{x}) = 10\log_{10}\left( \sum_{i=1}^{L}\lvert a_i(\mathbf{x})\rvert^{2} \right),
\end{equation}
which represents the received power (in dB), up to the fixed
transmit power, as a function of the position $\mathbf{x}$.
Evaluating the function $P(\mathbf{x})$ on a uniform grid of size ${H\times W}$ over the area
$\mathcal{A}$ yields the radio map $\mathbf{P}\in\mathbb{R}^{H\times W}$, an image
whose pixels store the path gain at the corresponding locations.

The goal of AIRMap~\cite{airmap} is to produce an estimate $\widehat{\mathbf{P}}$
of the radio map $\mathbf{P}$ using as input the information about terrain
elevation and building heights. This information is encoded in the elevation map
$\mathbf{E}\in\mathbb{R}^{H\times W}$, which is defined on the same
grid of the radio map. Together, the region $\mathcal{A}$ with its elevation map $\mathbf{E}$, the Tx location $\mathbf{x}_{\mathrm{Tx}}$, and the Rx locations at which path-gain measurements are collected define a deployment.

\subsection{AIRMap}\label{subsec:airmap}

\begin{figure}[htbp]
\centering
\includegraphics[width=\linewidth]{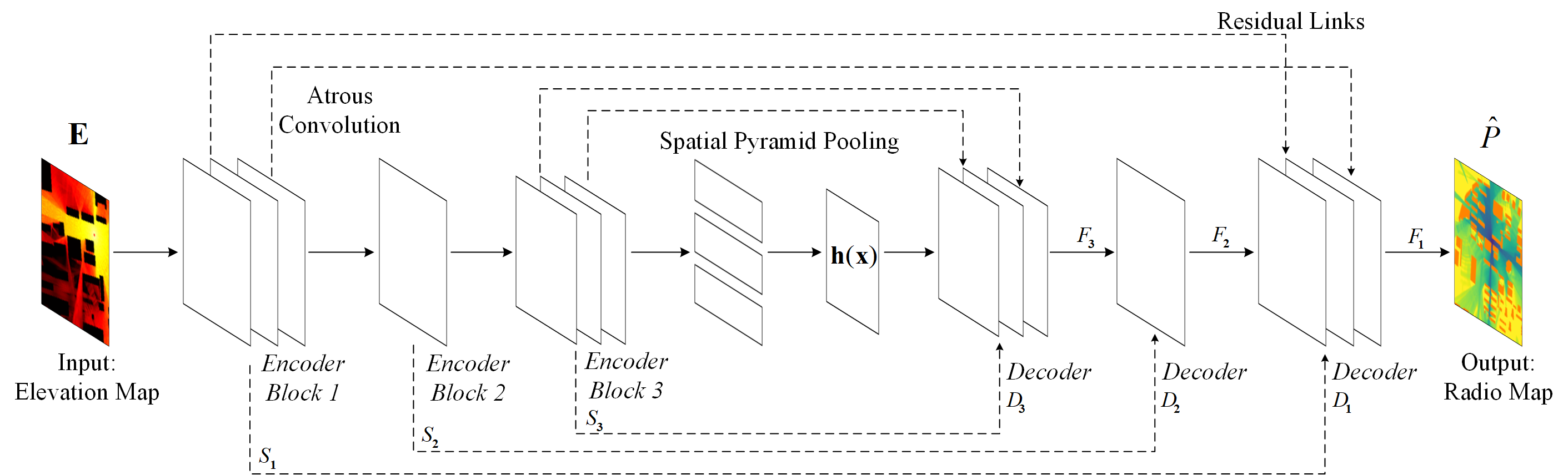}
\caption{Architecture of AIRMap~\cite{airmap}, consisting of a U-Net encoder--decoder with skip connections that maps the elevation map $\mathbf{E}$ to the path-gain map $\widehat{\mathbf{P}}$.}
\label{fig:framework}
\end{figure}

AIRMap is a neural network $f_{\boldsymbol{\theta}}$ that
maps the elevation map $\mathbf{E}$ to the predicted path-gain field $\widehat{\mathbf{P}}$ in a single forward pass, i.e., 
\begin{equation}\label{eq:surrogate}
  \widehat{\mathbf{P}} = f_{\boldsymbol{\theta}}(\mathbf{E}),
\end{equation}
\begin{equation}\label{eq:pixel_def}
	\widehat{P}(\mathbf{x}) \triangleq [\widehat{\mathbf{P}}]_{\mathbf{x}}, \quad \mathbf{x}\in\mathcal{A},
\end{equation}
As shown in Figure~\ref{fig:framework}, AIRMap~\cite{airmap} adopts a U-Net encoder--decoder architecture with skip connections. Once trained, it generates a radio map from the elevation map $\mathbf{E}$ in about $3$~ms, more than $50$ times faster than Sionna RT on the same GPU.

AIRMap is trained on synthetic data generated by ray tracing. For a
large set of transmitter locations, the ray tracer evaluates the path
gain~\eqref{eq:pathgain} over each scene from its 3D geometry,
producing pairs of co-registered elevation and radio maps that serve as inputs
and targets. Specifically, the parameters $\boldsymbol{\theta}$ are learned by minimizing a
pixel-wise regression loss between the prediction $f_{\boldsymbol{\theta}}(\mathbf{E})$ and the ray-traced map $\mathbf{P}$ over
a training set of locations $\mathbf{x}$.

In order to partially correct the bias caused by the use of synthetic data~\cite{ruah2026bridge}, AIRMap calibration leverages limited field data evaluated at $N$ positions $\{\mathbf{x}_i\}_{i=1}^N$. Accordingly, a calibration dataset $\mathcal{D}=\{(\mathbf{x}_{i}, y_{i})\}_{i=1}^{N}$ is available, where $y_{i}=P(\mathbf{x}_i)$ is the path
gain measured at location $\mathbf{x}_{i}$. These data are used to correct the predicted map $\widehat{P}(\mathbf{x})$ in~\eqref{eq:pixel_def} with a single global affine transformation that produces the calibrated map
\begin{equation}\label{eq:affine}
  \widehat{P}_{\mathrm{cal}}(\mathbf{x}) = \alpha\,\widehat{P}(\mathbf{x}) + \beta_0,
\end{equation}
whose scale $\alpha$ and offset $\beta_0$ are shared by all locations. The parameters $(\alpha,\beta_0)$ are obtained from dataset $\mathcal{D}$ by minimizing the empirical quadratic loss as
\begin{equation}\label{eq:affinefit}
  (\alpha,\beta_0) = \arg\min_{\alpha,\beta_0}
  \sum_{i=1}^{N}\big(y_{i}-\alpha\,\widehat{P}(\mathbf{x}_{i})-\beta_0\big)^{2}.
\end{equation}
This yields the solution
\begin{equation}\label{eq:affine_solution}
	\alpha^* = \frac{\sum_{i=1}^{N} (y_i - \bar{y})(\widehat{P}(\mathbf{x}_i) - \bar{P})}{\sum_{i=1}^{N} (\widehat{P}(\mathbf{x}_i) - \bar{P})^2},
	\quad \text{and} \quad
	\beta_0^* = \bar{y} - \alpha^* \bar{P},
\end{equation}
where $\bar{y} = \frac{1}{N}\sum_{i=1}^N y_i$ and $\bar{P} = \frac{1}{N}\sum_{i=1}^N \widehat{P}(\mathbf{x}_i)$.

\subsection{Location-Specific Calibration}\label{subsec:gap}
As discussed, AIRMap~\cite{airmap} applies the constant correction~\eqref{eq:affine} to the predicted map $\widehat{P}(\mathbf{x})$. In practice, however, the residual $P(\mathbf{x}) - \widehat{P}(\mathbf{x})$ between the true and the predicted path gain generally depends on local properties, such as the exact electromagnetic characteristics of building surfaces, clutter and vegetation, and geometric errors, which are specific to the location $\mathbf{x}$ (see Figure~\ref{fig:intro_gap}). To account for this, the goal of this paper is to design a location-aware calibration procedure that produces a better estimate of the residual $P(\mathbf{x}) - \widehat{P}(\mathbf{x})$ from the in-context measurements $\mathcal{D}$, while also producing an estimate $\sigma^{2}(\mathbf{x})$ of the uncertainty associated with the calibrated radio map.

\section{Location-Aware In-Context Calibration}\label{sec:proposed}

In this section, we present in-context calibration-AIRMap (ICC-AIRMap), a location-aware calibration of the radio map predictions. From the in-context measurements $\mathcal{D}$ described in Section~\ref{subsec:airmap}, ICC-AIRMap estimates the residual $P(\mathbf{x})-\widehat{P}(\mathbf{x})$ as a function of location $\mathbf{x}$ and returns, at every pixel, a calibrated path gain together with a predictive uncertainty $\sigma^{2}(\mathbf{x})$, without retraining the network or collecting dense measurements. We specifically introduce first an implementation based on non-parametric inference via a GP that only uses data from the given deployment, and then present a parametric method that can leverage data from multiple deployments.

\subsection{ICC-AIRMap}\label{subsec:icc-airmap}

ICC-AIRMap corrects the AIRMap output $\widehat{P}(\mathbf{x})$ in~\eqref{eq:pixel_def} with a location-dependent term built from the residuals
\begin{equation}\label{eq:residual_def}
  r_i = y_i - \alpha\,\widehat{P}(\mathbf{x}_i) - \beta_0, \qquad i=1,\dots,N,
\end{equation}
left on the calibration dataset $\mathcal{D}$ by the location-independent calibration~\eqref{eq:affine}, collected in the vector $\mathbf{r}=[r_1,\dots,r_N]^{\!\top}$. In particular, we adopt the location-specific linear model
\begin{equation}\label{eq:unified}
  \widehat{P}_{\mathrm{cal}}(\mathbf{x}) = \alpha\,\widehat{P}(\mathbf{x}) + \beta_0
  + \sum_{i=1}^{N} w_i(\mathbf{x})\, r_i,
\end{equation}
where the weights $w_i(\mathbf{x})$ depend on the location $\mathbf{x}$. The purpose of each weight $w_i(\mathbf{x})$ is to capture the similarity between the residual at the query location $\mathbf{x}$, which is unknown, and the residual $r_i$ at the measured location $\mathbf{x}_i$. Note that model~\eqref{eq:unified} reduces to a location-independent affine correction whenever the weights $w_i(\mathbf{x})$ do not depend on the location $\mathbf{x}$, since the sum then contributes a constant offset. As mentioned, we explore two implementations of model~\eqref{eq:unified}. The first applies a non-parametric model for the weights $w_i(\mathbf{x})$ based on a GP with a fixed kernel, while the second leverages a neural network meta-learned across deployments.

\subsection{ICC-AIRMap-GP: Gaussian Process-Based Calibration}\label{subsec:gp}
In order to derive a calibration map of the form~\eqref{eq:unified}, ICC-AIRMap-GP models the path-gain field $P(\mathbf{x})$ as the AIRMap prediction $\widehat{P}(\mathbf{x})$ rescaled by a global factor $\alpha$ and corrected by a spatially varying offset, i.e.,
\begin{equation}\label{eq:gpmodel}
	P(\mathbf{x}) = \alpha\,\widehat{P}(\mathbf{x}) + \beta(\mathbf{x})
	+ \varepsilon, \quad \text{with } \varepsilon\sim\mathcal{N}(0,\sigma_n^{2}),
\end{equation}
where $\beta(\mathbf{x})$ is the location-dependent correction, and $\varepsilon$ accounts for unmodeled, location-independent errors. According to model~\eqref{eq:gpmodel}, the systematic, deployment-wide part of the bias is absorbed by the scaling factor $\alpha$, while the residual term $\beta(\mathbf{x})$ accounts for location-specific residual errors. Specifically, the correction field is assigned a GP prior~\cite{rasmussen},
\begin{equation}\label{eq:gpprior}
  \beta(\mathbf{x}) \sim \mathcal{GP}\!\big(\beta_0,\, k(\mathbf{x},\mathbf{x}')\big),
\end{equation}
with a squared-exponential kernel
\begin{equation}\label{eq:kernel}
  k(\mathbf{x},\mathbf{x}') = \sigma_f^{2}
  \exp\!\Big(-\tfrac{\lVert \mathbf{x}-\mathbf{x}'\rVert^{2}}{2\ell^{2}}\Big),
\end{equation}
whose length-scale $\ell$ reflects the spatial correlation of the residual error and whose variance $\sigma_f^{2}$ reflects its magnitude. A larger length-scale indicates correlations across larger distances. As discussed next, all the hyperparameters
$(\alpha,\beta_0,\sigma_f,\ell,\sigma_n)$ are determined from the calibration data $\mathcal{D}$.

Let $\mathbf{y}=[y_1,\dots,y_N]^{\!\top}$ be the vector of calibration measurements, $\widehat{\mathbf{p}}=[\widehat{P}(\mathbf{x}_1),\dots,\widehat{P}(\mathbf{x}_N)]^{\!\top}$ the corresponding AIRMap estimates, and let the prior mean under model~\eqref{eq:gpmodel} be $\boldsymbol{\mu}=\alpha\widehat{\mathbf{p}}+\beta_0\mathbf{1}$, where $\mathbf{1} \in \mathbb{R}^N$ is an all-one vector. Given the model in~\eqref{eq:gpmodel}--\eqref{eq:kernel}, the calibrated path gain and its variance at any query location $\mathbf{x}$ are given in closed form by the standard GP posterior, yielding~\cite{rasmussen}
\begin{align}
  \widehat{P}_{\mathrm{cal}}(\mathbf{x})
    &= \alpha\widehat{P}(\mathbf{x}) + \beta_0
       + \mathbf{k}(\mathbf{x})^{\!\top}\mathbf{C}^{-1}(\mathbf{y}-\boldsymbol{\mu}),
       \label{eq:postmean}\\
  \sigma^{2}(\mathbf{x})
    &= k(\mathbf{x},\mathbf{x})
       - \mathbf{k}(\mathbf{x})^{\!\top}\mathbf{C}^{-1}\mathbf{k}(\mathbf{x})
       + \sigma_n^{2},
       \label{eq:postvar}
\end{align}
where $\mathbf{C}=\mathbf{K}+\sigma_n^{2}\mathbf{I}$, $[\mathbf{K}]_{ij}=k(\mathbf{x}_i,\mathbf{x}_j)$, and $[\mathbf{k}(\mathbf{x})]_i=k(\mathbf{x}_i,\mathbf{x})$. Evaluating~\eqref{eq:postmean} over all pixels produces the calibrated map $\widehat{\mathbf{P}}_{\mathrm{cal}}$, while the map~\eqref{eq:postvar} provides a location-specific uncertainty estimate. Note that the posterior mean~\eqref{eq:postmean} is of the form~\eqref{eq:unified} with weights
\begin{equation}\label{eq:gp_weights_def}
	w_i(\mathbf{x}) = \left[ \mathbf{k}(\mathbf{x})^\top \mathbf{C}^{-1} \right]_i.
\end{equation}

The hyperparameters
$\boldsymbol{\Theta}=\{\alpha,\beta_0,\sigma_f,\ell,\sigma_n\}$ are estimated
by maximizing the log-marginal likelihood of the calibration data $\mathcal{D}$ \cite{simeone2022machine}, i.e.,
\begin{equation}\label{eq:mll}
	\max_{\boldsymbol{\Theta}} \log p(\mathbf{y}\mid\boldsymbol{\Theta})
	= -\tfrac{1}{2}(\mathbf{y}-\boldsymbol{\mu})^{\!\top}\mathbf{C}^{-1}
	(\mathbf{y}-\boldsymbol{\mu})
	-\tfrac{1}{2}\log|\mathbf{C}| -\tfrac{N}{2}\log 2\pi .
\end{equation}
In practice, we carry out the optimization in~\eqref{eq:mll} in two steps: the affine parameters
$(\alpha,\beta_0)$ are first obtained via the closed form~\eqref{eq:affine_solution}, and then the remaining hyperparameters $(\sigma_f,\ell,\sigma_n)$ are optimized
by maximizing~\eqref{eq:mll} separately for each Tx, with the length-scale
constrained to an upper bound $\ell_{\max}$. The full ICC-AIRMap-GP procedure is summarized in Algorithm~\ref{alg:gp}.

\begin{algorithm}[t]
\caption{ICC-AIRMap-GP Calibration}\label{alg:gp}
\begin{algorithmic}[1]
\STATE \textbf{Input:} elevation map $\mathbf{E}$; in-context
       measurements $\mathcal{D}=\{(\mathbf{x}_i,y_i)\}_{i=1}^{N}$; trained
       AIRMap $f_{\boldsymbol{\theta}}$
\STATE $\widehat{\mathbf{P}}\gets f_{\boldsymbol{\theta}}(\mathbf{E})$ by~\eqref{eq:surrogate}
\STATE Fit $(\alpha,\beta_0)$ by~\eqref{eq:affine_solution}
\STATE Estimate $(\sigma_f,\ell,\sigma_n)$ by maximizing~\eqref{eq:mll}
\STATE Precompute $\mathbf{C}^{-1}(\mathbf{y}-\boldsymbol{\mu})$
\FORALL{pixels $\mathbf{x}\in\mathcal{A}$}
  \STATE Evaluate $\widehat{P}_{\mathrm{cal}}(\mathbf{x})$ by~\eqref{eq:postmean}
         and $\sigma^{2}(\mathbf{x})$ using~\eqref{eq:postvar}
\ENDFOR
\STATE \textbf{Output:} calibrated map $\widehat{\mathbf{P}}_{\mathrm{cal}}$ and
       uncertainty map $\boldsymbol{\sigma}^{2}$
\end{algorithmic}
\end{algorithm}

\subsection{ICC-AIRMap-CA: In-Context Cross-Attention Calibration}\label{subsec:icl}
ICC-AIRMap-GP corrects the AIRMap residual with a kernel whose form~\eqref{eq:kernel} is learned using only deployment-specific data as in~\eqref{eq:mll}. An alternative approach is to directly learn the weight mapping $w_i(\mathbf{x})$ in~\eqref{eq:unified} by leveraging data from multiple deployments. Specifically, as described next, ICC-AIRMap-CA models weights $\{w_i(\mathbf{x})\}_{i=1}^N$ via softmax cross-attention~\cite{vaswani2017attention, tsai2019transformer}.

\subsubsection{Prediction}\label{subsubsec:ca_pred}
To elaborate, let $\mathbf{h}(\mathbf{x})\in\mathbb{R}^{d_e}$ denote the feature of the (frozen) AIRMap encoder at location $\mathbf{x}$ (see Figure~\ref{fig:framework}), obtained by concatenating the bottleneck feature with the features of intermediate encoder levels, each projected to a lower dimension by a learnable linear map and all sampled at $\mathbf{x}$ by bilinear interpolation. The encoder features $\mathbf{h}(\mathbf{x}_i)$ at the $N$ calibration locations are linearly projected to obtain the keys, while the feature $\mathbf{h}(\mathbf{x})$ at the query location is projected to yield the query, with the context residuals $r_i$ acting as the values. 

Cross-attention is applied with $N_h$ heads. Head $h$ evaluates keys $\{\mathbf{k}^h_i = \mathbf{W}^h_k \mathbf{h}(\mathbf{x}_i)\}_{i=1}^N$ and query $\mathbf{q}^h(\mathbf{x}) = \mathbf{W}^h_q\,\mathbf{h}(\mathbf{x})$, with learnable matrices $\mathbf{W}^h_q\in\mathbb{R}^{d\times d_e}$ and $\mathbf{W}^h_k\in\mathbb{R}^{d\times d_e}$. Specifically, following \cite{bhojanapalli2020low, ainslie2023gqa}, we adopt the parametrization $\mathbf{W}^h_k = \mathbf{W}^h_2\mathbf{W}_1$, with
$\mathbf{W}_1\in\mathbb{R}^{d_b\times d_e}$ being shared across heads and $\mathbf{W}^h_2\in\mathbb{R}^{d\times d_b}$ being head-specific. This way, the keys of all heads are constrained to a common $d_b$-dimensional subspace with $d_b\ll N_hd$. Each weight $w_i^h(\mathbf{x})$ for head $h$ is then given by the softmax function applied to the similarity between position $\mathbf{x}$ and $\mathbf{x}_i$ as measured by the standard cross-attention inner product $\mathbf{q}^h(\mathbf{x})^\top\mathbf{k}^h_i$ and by a geometric offset proportional to the squared distance $\Vert{}\mathbf{x} - \mathbf{x}_i\Vert{}^2$. In particular, we set the weight as
\begin{equation}\label{eq:nn_weights}
	w^h_i(\mathbf{x}) = \frac{\exp\left( \frac{\mathbf{q}^h(\mathbf{x})^\top \mathbf{k}^h_i}{\tau\sqrt{d}} - s_h\gamma_h \|\mathbf{x} - \mathbf{x}_i\|^2 \right)}{\sum_{j=1}^{N} \exp\left( \frac{\mathbf{q}^h(\mathbf{x})^\top \mathbf{k}^h_j}{\tau\sqrt{d}} - s_h\gamma_h \|\mathbf{x} - \mathbf{x}_j\|^2 \right)},
\end{equation}
where $\gamma_h$ is a learnable scale. The temperature $\tau>0$ sets the weight of the content term relative to the distance term, and the factor $s_h>0$ rescales the length-scale of head $h$. Both are adapted to each deployment as described below. 

The weights of the $N_h$ heads are combined with learnable mixture weights $\pi_h\geq0$, $\sum_{h}\pi_h=1$, and scaled by a learnable factor $\lambda\in[0,1]$, yielding the final weights,
\begin{equation}\label{eq:nn_heads}
  w_i(\mathbf{x}) = \lambda\sum_{h=1}^{N_h} \pi_h\, w^h_i(\mathbf{x}),
\end{equation}
which satisfy the sum $\sum_{i=1}^{N} w_i(\mathbf{x})=\lambda$. Overall, each head $h$ yields the estimate
\begin{equation}\label{eq:ca_head_pred}
	\widehat{P}^h(\mathbf{x})
	= \alpha\,\widehat{P}(\mathbf{x}) + \beta_0
	+ \lambda\sum_{i=1}^{N} w_i^h(\mathbf{x})\,r_i,
\end{equation}
and the final prediction~\eqref{eq:unified} is given by $\widehat{P}_{\mathrm{cal}}(\mathbf{x})=\sum_{h=1}^{N_h}\pi_h\,\widehat{P}^h(\mathbf{x})$. As we further discuss below, the disagreement among the heads, defined as $D(\mathbf{x})=\sum_{h=1}^{N_h}\pi_h\big(\widehat{P}^h(\mathbf{x})-\widehat{P}_{\mathrm{cal}}(\mathbf{x})\big)^{2}$, can be taken as a measure of predictive uncertainty~\cite{lakshminarayanan2017simple}. As special cases, with $\lambda=0$, the resulting prediction $\widehat{P}_{\mathrm{cal}}$~\eqref{eq:unified} with weights~\eqref{eq:nn_heads} reduces to the global affine calibration~\eqref{eq:affine}. Furthermore, compared with the weights~\eqref{eq:gp_weights_def}, the kernel used in the weights~\eqref{eq:nn_weights} is content-dependent, as it is a function of the entire dataset $\mathcal{D}$, and the whitening by the matrix $\mathbf{C}^{-1}$ is replaced by the softmax normalization. Following attentive neural processes~\cite{kim2019attentive}, ICC-AIRMap-CA outputs at each location $\mathbf{x}$ not only the prediction $\widehat{P}_{\mathrm{cal}}(\mathbf{x})$ in~\eqref{eq:unified} with weights~\eqref{eq:nn_heads}, but also a standard deviation obtained using the disagreement $D(\mathbf{x})$. We refer to Appendix~\ref{app:ca_sigma} for details.

\subsubsection{Training}\label{subsubsec:ca_train}
The $2N_h+2$ parameters $\boldsymbol{\vartheta}=\{s_h,\pi_h,\tau,\lambda\}$ defining the weights~\eqref{eq:nn_heads} are adapted to each deployment using the calibration data $\mathcal{D}$. In contrast, the attention parameters $\boldsymbol{\phi} = \{\mathbf{W}_1,\mathbf{W}^h_2,\mathbf{W}^h_q\}$ and the scales $\{\gamma_h\}_{h=1}^{N_h}$ in~\eqref{eq:nn_weights} are learned offline using data from multiple deployments.

For the weight parameters $\boldsymbol{\vartheta}$, the calibration measurements are divided into held-out groups, and each measurement $y_j$ is predicted from the measurements outside its group. Denoting by $\widehat{P}_{\mathrm{cal}}^{(-j)}(\mathbf{x}_j;\boldsymbol{\vartheta})$ the resulting prediction, we minimize the loss
\begin{equation}\label{eq:tta_loss}
    \mathcal{L}(\boldsymbol{\vartheta}) = \frac{1}{N}\sum_{j=1}^{N}
  \big(y_j-\widehat{P}_{\mathrm{cal}}^{(-j)}(\mathbf{x}_j;\boldsymbol{\vartheta})\big)^{2}
  + \frac{1}{2\rho^{2}}\big\lVert\boldsymbol{\vartheta}-\boldsymbol{\vartheta}_0\big\rVert^{2},
\end{equation}
where the second term keeps $\boldsymbol{\vartheta}$ close to a learned initialization $\boldsymbol{\vartheta}_0$. As detailed next, the initialization $\boldsymbol{\vartheta}_0$ is optimized together with the parameters $(\boldsymbol{\phi},\{\gamma_h\}_{h=1}^{N_h})$.

Let $\mathcal{S}$ denote a set of training deployments. Each deployment $s\in\mathcal{S}$ provides an elevation map $\mathbf{E}_s$ and a reference map $\mathbf{P}_s$, which serves as the reference path gain. For each deployment, a budget $N$ is drawn at random, and $N$ context locations $\{\mathbf{x}^s_i\}_{i=1}^{N}$ are selected among the Rx locations of the deployment, with the reference values $y^s_i=P_s(\mathbf{x}^s_i)$ forming the labels. The prediction $\widehat{P}_s(\mathbf{x})$ is optimized based on a subset of the pairs $(\mathbf{x}^s_i,y^s_i)$ using the per-deployment optimization~\eqref{eq:tta_loss}, while the remaining Rx locations $\mathcal{T}_s$ serve as targets. The parameters $(\boldsymbol{\phi},\{\gamma_h\}_{h=1}^{N_h},\boldsymbol{\vartheta}_0)$ are then optimized by

\begin{algorithm}[t]
	\caption{ICC-AIRMap-CA Calibration}\label{alg:icl}
	\begin{algorithmic}[1]
		\STATE \textbf{Input:} elevation map $\mathbf{E}$; in-context
		measurements $\mathcal{D}=\{(\mathbf{x}_i,y_i)\}_{i=1}^{N}$; trained
		AIRMap $f_{\boldsymbol{\theta}}$; trained parameters $\boldsymbol{\phi}$, $\{\gamma_h\}_{h=1}^{N_h}$, $\boldsymbol{\vartheta}_0$, and $g$
		\STATE $\widehat{\mathbf{P}}\gets f_{\boldsymbol{\theta}}(\mathbf{E})$ by~\eqref{eq:surrogate};
		extract encoder features $\mathbf{h}(\cdot)$
		\STATE Fit $(\alpha,\beta_0)$ by~\eqref{eq:affine_solution}
		\STATE $r_i \gets y_i - \alpha\widehat{P}(\mathbf{x}_i) - \beta_0$ for $i=1,\dots,N$
		\STATE $\mathbf{k}^h_i \gets \mathbf{W}^h_k\mathbf{h}(\mathbf{x}_i)$;\;
		$\mathbf{q}^h(\mathbf{x}) \gets \mathbf{W}^h_q\mathbf{h}(\mathbf{x})$
		\STATE Adapt $\boldsymbol{\vartheta}$ by minimizing~\eqref{eq:tta_loss}, starting from $\boldsymbol{\vartheta}_0$
		\FORALL{pixels $\mathbf{x}\in\mathcal{A}$}
		\STATE Evaluate the attention weights $w_i(\mathbf{x})$ by
		\eqref{eq:nn_weights}--\eqref{eq:nn_heads} with the adapted $\boldsymbol{\vartheta}$ and the calibrated value
		$\widehat{P}_{\mathrm{cal}}(\mathbf{x})$ using~\eqref{eq:unified}
		\STATE Evaluate $\sigma(\mathbf{x})$ by~\eqref{eq:ca_var}
		\ENDFOR
		\STATE \textbf{Output:} calibrated map $\widehat{\mathbf{P}}_{\mathrm{cal}}$ and
		uncertainty map $\boldsymbol{\sigma}$
	\end{algorithmic}
\end{algorithm}

\begin{equation}\label{eq:nn_loss}
		(\boldsymbol{\phi},\{\gamma_h\},\boldsymbol{\vartheta}_0) \in \arg\min_{\boldsymbol{\phi},\,\{\gamma_h\},\,\boldsymbol{\vartheta}_0}
	\sum_{s\in\mathcal{S}}
	\frac{1}{|\mathcal{T}_s|}\sum_{\mathbf{x}\in\mathcal{T}_s}
	\ell_{\delta}\big(\widehat{P}_s(\mathbf{x})-P_s(\mathbf{x})\big),
\end{equation}
where $\ell_{\delta}$ is the Huber loss~\cite{huber1992robust}, which is selected to control the effect of outliers in the meta-learning objective~\eqref{eq:nn_loss}.

\section{Dataset Construction and Measurement Campaign}\label{sec:dataset}

In order to validate ICC-AIRMap, we generate ray-traced radio maps over a large urban area to use as training data for AIRMap, and we also carry out corresponding field measurements for calibration.

\subsection{Ray-Traced Dataset}\label{subsec:scene}
The ray-traced dataset covers an approximately $15\times30$~km region of Beijing (latitudes $39.7719^\circ$--$40.0531^\circ$N, longitudes $116.1252^\circ$--$116.5801^\circ$E), including dense urban areas
and open districts. The 3D city model combines terrain elevations from FABDEM~\cite{fabdem}, building footprints from OpenStreetMap~\cite{osm}, and building heights from CNBH~\cite{cnbh}. All three layers are projected onto the same coordinate system (EPSG:32650, UTM zone~50N) and shifted to a local origin for numerical stability.

Building heights are assigned using CNBH values within each footprint. We use the median when it lies within $[3,120]$~m. Otherwise, we consider the mean, the maximum, and finally a default height of $15$~m. This procedure assigns heights to $45{,}911$ buildings. The default is used for approximately $2.1\%$ of them, and most heights lie between $6$ and $39$~m.

\begin{figure}[htbp]
	\centering
	\subfloat[BJTU campus]{\includegraphics[width=0.62\linewidth]{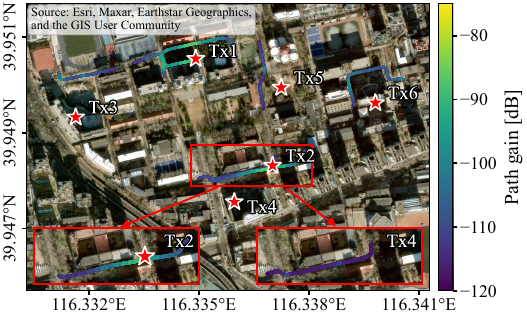}\label{fig:campaign_campus}}\par\vspace{2mm}
	\subfloat[Urban canyon]{\includegraphics[width=0.62\linewidth]{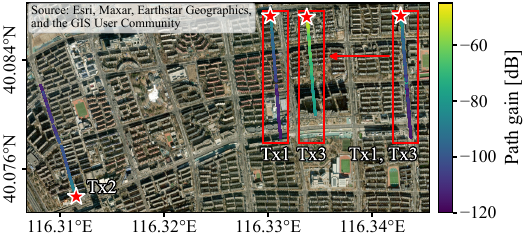}\label{fig:campaign_canyon}}
	\caption{Rx routes of the measurement campaign in the (a) campus and (b)
		urban-canyon scenarios, colored by the measured path gain.}
	\label{fig:campaign}
\end{figure}

Each building footprint is raised from its base elevation to its assigned height, and the buildings are merged into a single mesh. Buildings are assigned ITU concrete and the terrain is assigned very-dry-ground material. Radio maps are then computed using Sionna RT~\cite{sionna}. Tx locations are sampled outside the building footprints. Each Tx uses a vertically polarized isotropic antenna and a fixed transmit power. Diffraction is enabled, the maximum interaction depth is set to $14$, and $10^{7}$ rays are launched per Tx. Each Tx produces a pair of co-registered, Tx-centered $200\times200$ images: an elevation map and the corresponding path-gain map defined in~\eqref{eq:pathgain}. The elevation map is min--max normalized to $[0,1]$ and inverted, so that higher elevations correspond to lower pixel values.

Two synthetic datasets are generated using this approach. A benchmark dataset matches the configuration of~\cite{airmap} with $240{,}000$ Txs over the full region, with the per-sample side length drawn uniformly between $500$~m and $3$~km (a fixed grid corresponding to $2.5$--$15$~m/pixel), augmented by $90^{\circ}$ rotations and horizontal/vertical flips, which preserve the Tx-centered geometry. A site-specific dataset $\mathcal{S}$, used to train the prior evaluated in Section~\ref{sec:results}, contains maps for $5{,}000$ Tx locations within a $5\times5$~km area around the BJTU campus, with Tx heights uniform in $1$--$30$~m, the Rx plane at $2.5$~m, and a fixed $400$~m side length ($2$~m/pixel), matching the low-mounted Txs and the extent of the measured routes. Both use a $70/15/15$ split, giving $168{,}000/36{,}000/36{,}000$ and $3{,}500/750/750$ maps, respectively. In addition, to expose ICC-AIRMap-CA to simulation-to-reality discrepancies during training, each Tx of $\mathcal{S}$ is also ray traced with randomized material parameters, interaction depth, diffraction, and building and Tx heights, and a spatially correlated shadowing field~\cite{tr38901} is added.

\subsection{Channel Measurement Campaign}\label{subsec:meas}
Field measurements are collected using the channel sounder described in~\cite{qiu2025, song}. The Tx uses a National Instruments PXIe-5673 vector signal generator, and the Rx uses a PXIe-5663 analyzer. The sounding signal is a $30$~MHz multi-carrier waveform, amplified with a gain of $39$~dB. The Tx uses an omnidirectional microstrip antenna, and the Rx uses a $16$-element dual-polarized cylindrical antenna array. A rubidium clock disciplined by the Global Navigation Satellite System provides synchronization.

Two contrasting sites are surveyed: the open BJTU campus and the dense Huilongguan street canyon. The campaign comprises six campus cases and three canyon cases.
Figure~\ref{fig:campaign} shows the measurement routes. In each case, a fixed Tx and a driven Rx provide path-gain measurements along the route through~\eqref{eq:cir}--\eqref{eq:pathgain}, together with the corresponding receiver coordinates. The main study is conducted at a carrier frequency of $5.9$~GHz. In addition, the six campus cases are measured over multiple carrier frequencies, providing the data used for the cross-frequency evaluation in Section~\ref{sec:results}.

\section{Experimental Results}\label{sec:results}

This section evaluates AIRMap and ICC-AIRMap on data described in Section~\ref{subsec:meas}, with the simulated prior evaluated at the measured Tx positions, and all accuracies computed on held-out data over the two surveyed sites, the BJTU campus and the Huilongguan (HLG) urban canyon.

\subsection{Experimental Setup}\label{subsec:res_setup}
We adopt a U-Net with a $1024$-channel bottleneck
($63.9$~million parameters), trained on the site-specific dataset described in Section~\ref{subsec:scene}. As a benchmark, we also evaluate a smaller U-Net
($37.6$~million parameters), following~\cite{airmap}. Both models are trained
with the AdamW optimizer under a cosine learning-rate schedule, Huber loss,
and normalized targets. We compare the global affine baseline of~\cite{airmap}, denoted by ICC-AIRMap, with the two proposed methods, ICC-AIRMap-GP and ICC-AIRMap-CA. We also evaluate the GP-based method of~\cite{abouamer2025prediction}, denoted by GP, whose kernel takes the AIRMap prediction $\widehat{P}(\mathbf{x})$ as an input together with the location $\mathbf{x}$. Its kernel, constant mean, and noise model follow the GP of~\cite{kallehauge2022predictive}.
ICC-AIRMap-GP uses the Gaussian kernel~\eqref{eq:kernel}, with hyperparameters
estimated per Tx by maximizing the marginal likelihood~\eqref{eq:mll}, as
described in Section~\ref{subsec:gp}. ICC-AIRMap-CA uses encoder feature dimension $d_e=1216$, projection dimension
$d=64$, key subspace dimension $d_b=64$, and $N_h=5$ attention heads, and is
trained with $8$ to $128$ context points per deployment under interpolation and $8$ to $64$ under extrapolation, using the Huber loss with $\delta=2.2$~dB. The regularization strength $\rho=1$ in~\eqref{eq:tta_loss} and the number of training epochs are selected on the synthetic validation deployments. The encoder features are taken from three levels at $4$, $8$, and $16$~m resolution and projected to $64$ dimensions, the scales $\gamma_h$ are initialized to length-scales of $3$, $20$, $50$, $100$, and $200$~m, the minimization of~\eqref{eq:tta_loss} uses $T=10$ gradient steps with per-parameter step sizes learned jointly with $\boldsymbol{\phi}$~\cite{li2017meta}, and the held-out groups are single measurements under interpolation and the cells of the $4\times4$ grid of the extrapolation protocol (Section~\ref{subsec:res_accuracy}) under extrapolation. The hidden layers of $g$ in~\eqref{eq:ca_var} have $64$ units, and its number of training epochs is selected in the same way.
Accuracy is
measured by the held-out root-mean-square error (RMSE) in dB between the
calibrated and the measured path gain, under the two protocols defined below.

\subsection{Baseline AIRMap Model}\label{subsec:res_prior}
\begin{figure}[htbp]
\centering
\includegraphics[width=\linewidth]{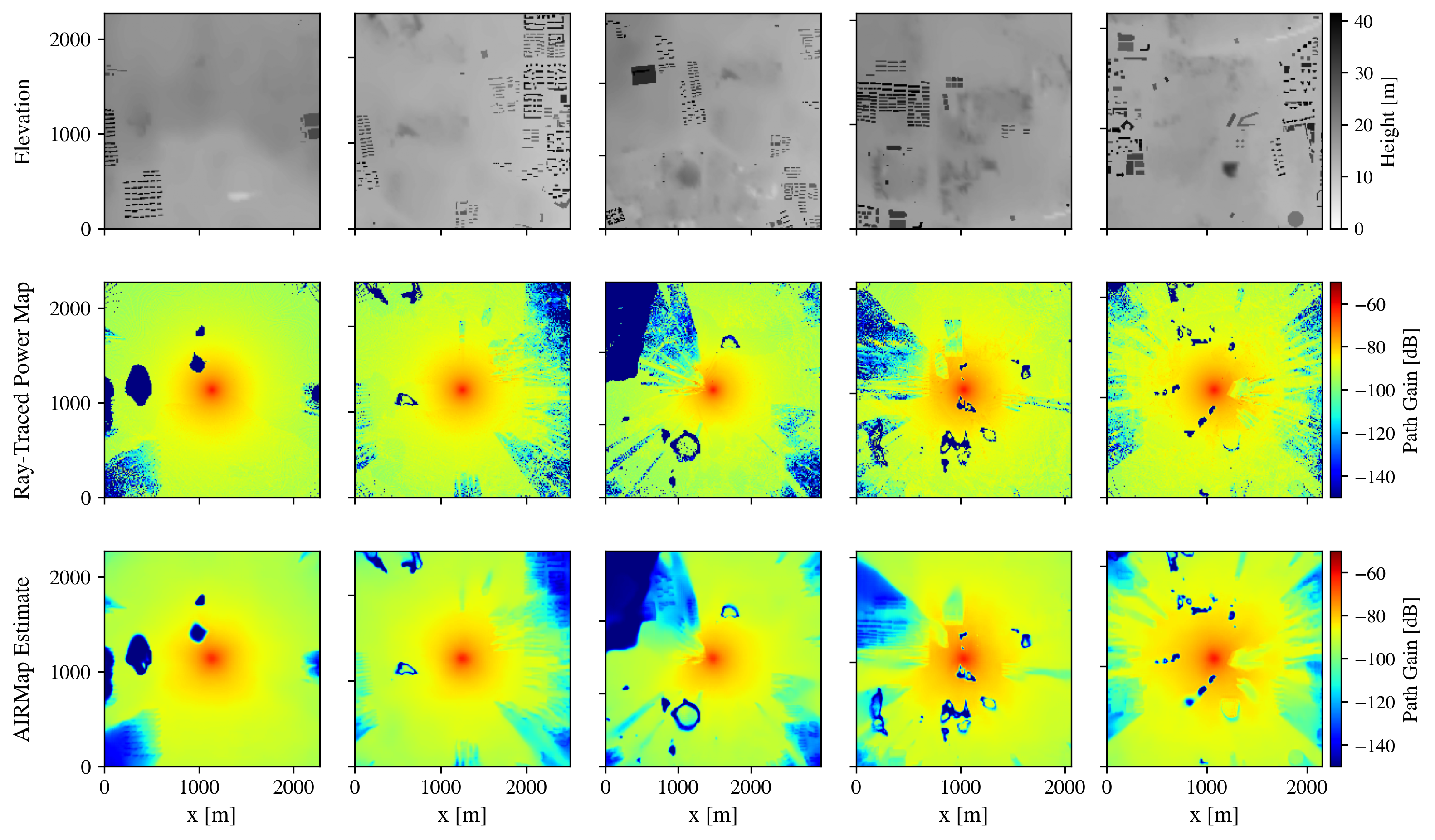}
\caption{Input elevation map (first row), ray-traced power map (second row), and
AIRMap estimate (third row). The five columns are representative held-out layouts.}
\label{fig:surrogate}
\end{figure}

The accuracy of the baseline AIRMap model is first evaluated before calibration. On the $750$ held-out ray-traced maps of the site-specific dataset, the per-map median RMSE is $8.59$~dB, with a median absolute error of $5.25$~dB. Beyond the numerical accuracy, as illustrated in Figure~\ref{fig:surrogate}, the AIRMap
model reproduces the main features of the ray-traced maps quite closely, recovering the strong line-of-sight region, the deep shadows behind buildings, and the diffraction fringes.

We now analyze the estimation residual for the AIRMap estimate
$\widehat{P}(\mathbf{x})$ on the real measured data. For each Tx, the residual before
calibration is $\tilde{r}_i = y_i - \widehat{P}(\mathbf{x}_i)$, and the residual left
by the global affine calibration~\eqref{eq:affine} is $r_i$ of~\eqref{eq:residual_def}. Both are formed at each Rx position $i=1,\dots,N$, with
Rx $i$ at position $\mathbf{x}_i$ and at a distance $u_i$ along the route.

\begin{figure}[htbp]
\centering
\subfloat[Before calibration]{\includegraphics[width=0.49\linewidth]{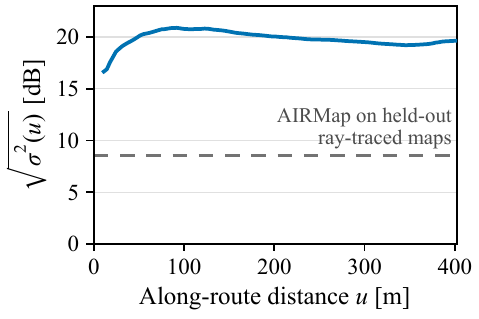}\label{fig:gap_power}}\hfil
\subfloat[After affine calibration]{\includegraphics[width=0.49\linewidth]{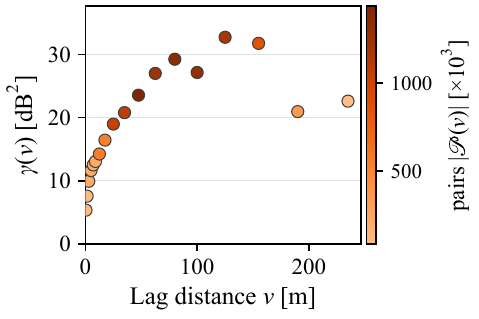}\label{fig:gap_vario}}
\caption{Empirical residual power and semivariogram of the simulation-to-reality
	gap along the BJTU campus measurement routes. (a) Residual power
	$\sigma^{2}(u)$ before calibration, computed over the first $u$ meters of each
	route. The dashed line denotes the median per-map RMSE achieved by AIRMap on
	held-out ray-traced maps. (b) Semivariogram $\gamma(v)$ of the residual after
	global affine calibration as a function of the separation $v$ between Rx
	positions. Marker intensity indicates the number of Rx pairs in each lag bin.}
\label{fig:gap}
\end{figure}

Two quantities are reported. The first is the empirical residual power
\begin{equation}\label{eq:res_power}
  \sigma^{2}(u) = \frac{1}{N(u)}\sum_{i:\,u_i<u} \tilde{r}_i^{2},
  \qquad
  N(u) = \sum_{i=1}^{N}\mathbf{1}(u_i<u),
\end{equation}
which measures how large the residual is over the first $u$ meters of the route.
As shown in Figure~\ref{fig:gap_power}, $\sigma^{2}(u)$ settles at about $387$~dB$^{2}$,
an RMS residual of about $19.7$~dB. The same model attains a per-map median RMSE of
$8.59$~dB on ray-traced data. Most of this gap is a constant offset, which the
affine calibration~\eqref{eq:affine} alone removes.

The second quantity is the empirical semivariogram of the residual left by the
affine calibration. For two Rx positions $\mathbf{x}_i$ and $\mathbf{x}_j$ measured from the same Tx, the lag is the Euclidean distance $\lVert\mathbf{x}_i-\mathbf{x}_j\rVert$ between them. The lags are grouped into bins whose width increases with the lag, and $\mathcal{P}(v)$ denotes the set of Rx pairs whose lag falls in the bin centered at $v$. The semivariogram is given by
\begin{equation}\label{eq:semivariogram}
  \gamma(v)=\frac{1}{2\lvert\mathcal{P}(v)\rvert}
  \sum_{(i,j)\in\mathcal{P}(v)}\big(r_i-r_j\big)^{2},
\end{equation}
which measures the variability of the residual at spatial scale $v$~\cite{cressie2015statistics}.
As shown in Figure~\ref{fig:gap_vario}, $\gamma(v)$ rises from approximately $5$~dB$^{2}$ at the shortest lags to $27$--$33$~dB$^{2}$ at lags of $60$--$155$~m. The residual after affine calibration is therefore spatially
correlated over distances of tens of meters, motivating location-dependent calibration.

\subsection{Calibration Accuracy}\label{subsec:res_accuracy}

\begin{figure}[htbp]
	\centering
	\subfloat[Interpolation --- 1-in-$K$ decimation]{\includegraphics[width=0.49\linewidth]{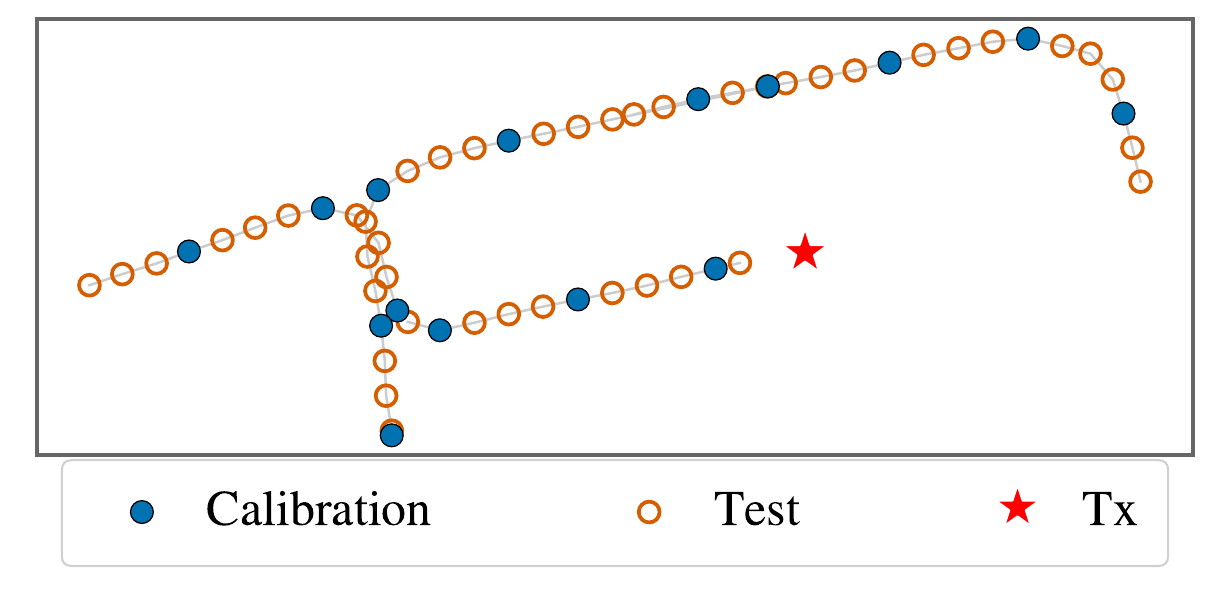}\label{fig:protocols_interp}}\hfil
	\subfloat[Extrapolation --- spatial cluster]{\includegraphics[width=0.49\linewidth]{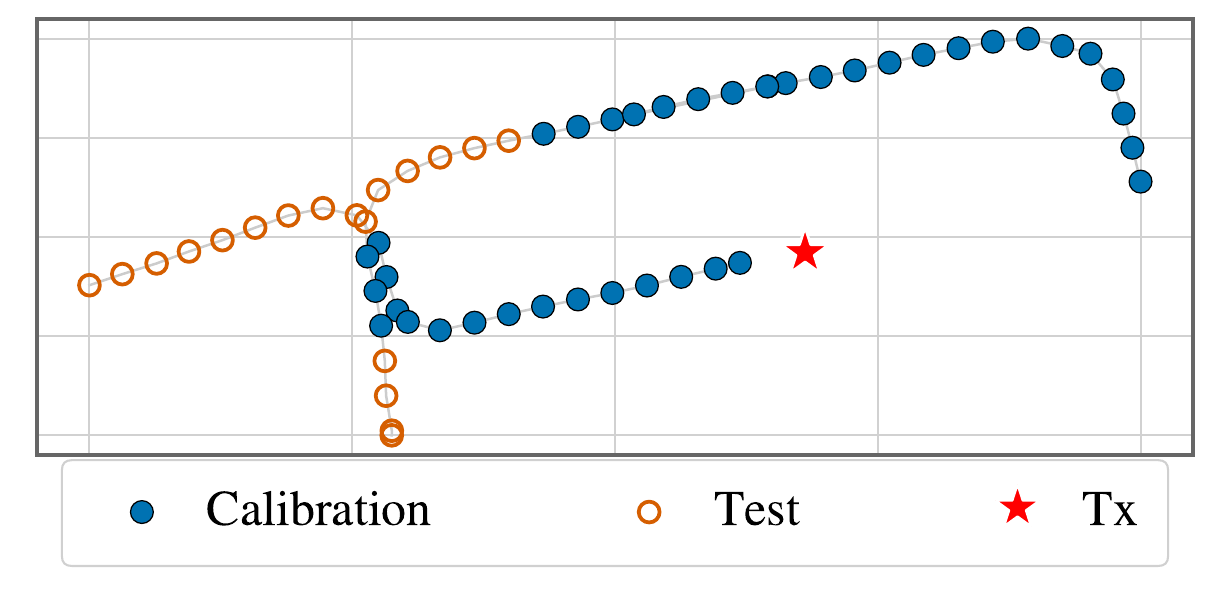}\label{fig:protocols_extrap}}
	\caption{Evaluation protocols on an example drive route. (a) Interpolation: every $K$th point is used for calibration, and the held-out test points lie between the calibration points. (b) Extrapolation: whole grid cells
		are held out, so the test points fall outside the calibrated regions.}
	\label{fig:protocols}
\end{figure}

\begin{table}[t]
	\caption{RMSE (dB) for interpolation and extrapolation under calibration
		dataset sizes $N\in\{8,32,128\}$ are shown. $^{\dagger}$Excluding Tx3, for which fewer than $128$ calibration points are available.\label{tab:rmse}}
	\centering
\renewcommand{\arraystretch}{1.15}
	\begin{tabular}{llccc}
		\hline
		Site & Method & $N{=}8$ & $N{=}32$ & $N{=}128$\\
		\hline
		\multicolumn{5}{l}{\emph{Interpolation}}\\
		BJTU & ICC-AIRMap~\cite{airmap} & 4.82 & 4.52 & 4.49\\
		& ICC-AIRMap-GP & 4.30 & 3.11 & 2.36\\
		& GP~\cite{abouamer2025prediction} & 4.46 & 2.90 & 2.20\\
		& ICC-AIRMap-CA & 4.42 & 3.12 & 2.60\\
		HLG  & ICC-AIRMap~\cite{airmap} & 3.37 & 3.19 & 3.17\\
		& ICC-AIRMap-GP & 3.29 & 2.31 & 1.45\\
		& GP~\cite{abouamer2025prediction} & 3.08 & 2.17 & 1.35\\
		& ICC-AIRMap-CA & 3.22 & 2.41 & 2.17\\
		\hline
		\multicolumn{5}{l}{\emph{Extrapolation}}\\
		BJTU & ICC-AIRMap~\cite{airmap} & 7.65 & 6.26 & 6.05$^{\dagger}$\\
		& ICC-AIRMap-GP & 7.53 & 5.68 & 5.82$^{\dagger}$\\
		& GP~\cite{abouamer2025prediction} & 7.07 & 5.68 & 5.81$^{\dagger}$\\
		& ICC-AIRMap-CA & 7.30 & 5.27 & 5.05$^{\dagger}$\\
		HLG  & ICC-AIRMap~\cite{airmap} & 4.55 & 4.26 & 4.18\\
		& ICC-AIRMap-GP & 4.52 & 4.17 & 4.10\\
		& GP~\cite{abouamer2025prediction} & 6.41 & 5.82 & 6.05\\
		& ICC-AIRMap-CA & 4.52 & 4.15 & 4.11\\
		\hline
	\end{tabular}
\end{table}

\begin{figure}[htbp]
	\centering
	\includegraphics[width=\linewidth]{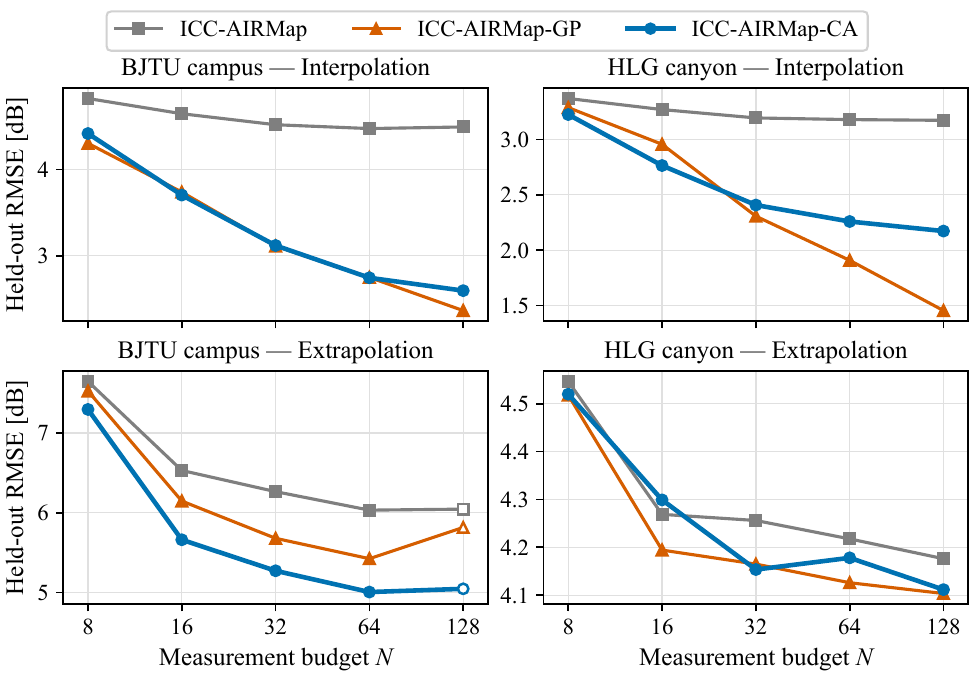}
	\caption{Held-out RMSE versus the number of calibration points $N$ (logarithmic
		scale), for ICC-AIRMap~\cite{airmap}, ICC-AIRMap-GP, and ICC-AIRMap-CA. Rows:
		interpolation (top) and extrapolation (bottom); columns: BJTU campus (left) and
		HLG canyon (right). Hollow markers at $N=128$ under extrapolation on the BJTU campus exclude Tx3, for which fewer than $128$ calibration points are available.}
	\label{fig:rmse_n}
\end{figure}

We evaluate calibration accuracy under the two protocols shown in Figure~\ref{fig:protocols}. Under \emph{interpolation}, every $K$th measurement along each route is selected for calibration, and the remaining measurements are used for testing. Under \emph{extrapolation}, approximately $40\%$ of the cells in a $4\times4$ spatial grid are reserved for testing, and calibration measurements are selected from the remaining cells. All methods use the same calibration and test splits, random seeds, and number of repetitions. Each smaller calibration set is a subset of the larger ones.

Table~\ref{tab:rmse} reports the held-out RMSE at three calibration dataset sizes
$N\in\{8,32,128\}$ for both sites and both evaluation protocols, while
Figure~\ref{fig:rmse_n} shows the RMSE over the whole range $N=8$ to $N=128$.

Under interpolation, the two GP-based methods continue to improve as measurements are added, while the RMSE of ICC-AIRMap-CA decreases more slowly from $N=32$ onward. At $N=128$, ICC-AIRMap-GP reduces the RMSE of ICC-AIRMap from $4.49$ to $2.36$~dB on the campus and from $3.17$ to $1.45$~dB in the canyon, corresponding to reductions of $47\%$ and $54\%$, respectively, and GP reaches $2.20$ and $1.35$~dB. At small measurement budgets, ICC-AIRMap-CA is comparable to ICC-AIRMap-GP on the campus and lower in the canyon, for example $2.76$~dB compared with $2.96$~dB at $N=16$.

Under extrapolation, ICC-AIRMap-CA achieves the lowest RMSE on the campus at most measurement budgets, reaching $5.05$~dB at $N=128$, compared with $5.82$~dB for ICC-AIRMap-GP and $6.05$~dB for ICC-AIRMap (excluding Tx3). In the canyon, ICC-AIRMap-GP and ICC-AIRMap-CA attain $4.10$ and $4.11$~dB at $N=128$, compared with $4.18$~dB for ICC-AIRMap, whereas the RMSE of GP exceeds that of ICC-AIRMap by up to $1.9$~dB, since its prediction reverts to a constant mean away from the calibration points.

\begin{figure}[htbp]
	\centering
	\includegraphics[width=\linewidth]{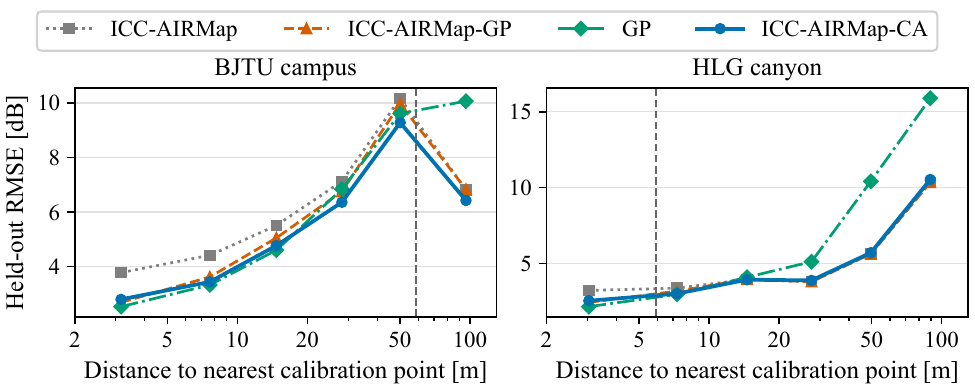}
	\caption{Held-out RMSE under extrapolation versus the distance from each test point to the nearest calibration point, for ICC-AIRMap~\cite{airmap}, ICC-AIRMap-GP, GP~\cite{abouamer2025prediction}, and ICC-AIRMap-CA, pooled over $N$. Each marker is placed at the median distance of its bin. Dashed lines mark the distance at which the semivariogram of the residual levels off.}
	\label{fig:rmse_dnn}
\end{figure}

These differences can be explained by comparing the distance from each test point to the nearest calibration point with the distance over which the residual is correlated. The semivariogram~\eqref{eq:semivariogram} of the residual levels off at a lag of about $59$~m on the campus and about $6$~m in the canyon. At $N=128$, the median distance from a test point to the nearest calibration point is $0.5$~m at both sites under interpolation, and $14$ and $15$~m on the campus and in the canyon under extrapolation. Figure~\ref{fig:rmse_dnn} shows the RMSE under extrapolation against the distance from each test point to the nearest calibration point.

ICC-AIRMap-GP estimates its length-scale separately for each deployment, with median values $\hat{\ell}$ between $2$ and $13$~m. This short length-scale suits dense interpolation. Pooled over $N$, ICC-AIRMap-GP attains a lower RMSE than ICC-AIRMap-CA at test points within $5$~m of a calibration point at both sites. Farther away, its correction decays back to the affine fit. On the campus under extrapolation, its RMSE at test points $40$--$80$~m from the nearest calibration point is $9.97$~dB, compared with $10.17$~dB for ICC-AIRMap.

ICC-AIRMap-CA instead mixes heads whose distance terms in~\eqref{eq:nn_weights} decay over about $4$, $25$, $73$, $150$, and $300$~m. These scales are learned across training deployments and change little under the adaptation~\eqref{eq:tta_loss}, which mainly adjusts the mixture weights $\pi_h$. Since the scales are not estimated from the calibration data, ICC-AIRMap-CA remains competitive at small $N$. With dense measurements, the weight of the shortest head grows, from $0.32$ at $N=8$ to $0.47$ at $N=128$ on the campus under interpolation, but more than half of the weight remains on heads of $25$~m and longer. These heads smooth out fine-scale variation and limit the gain from additional measurements. The same heads carry the correction to distant test points. On the campus under extrapolation, ICC-AIRMap-CA attains the lowest RMSE at test points more than $20$~m from the nearest calibration point, for example $9.28$~dB at $40$--$80$~m.

In the canyon, $75\%$ of the extrapolation test points lie more than $10$~m from the nearest calibration point, beyond the $6$~m correlation distance of the residual. At these points, the three methods differ by at most $0.2$~dB.

\begin{figure}[htbp]
	\centering
	\includegraphics[width=0.5\linewidth]{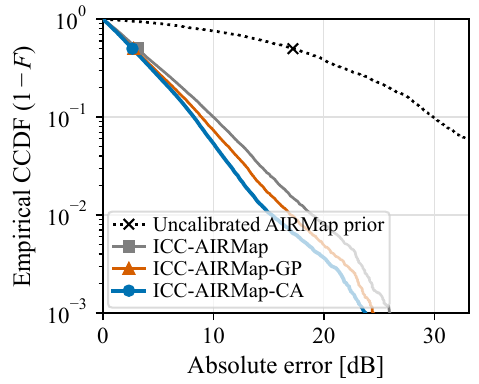}
	\caption{Empirical CCDF of the held-out absolute error, in dB, on the BJTU campus under spatial extrapolation with $N=64$ calibration points, for the
		uncalibrated AIRMap prior, ICC-AIRMap~\cite{airmap}, ICC-AIRMap-GP, and
		ICC-AIRMap-CA, with markers denoting per-curve medians.}
	\label{fig:calibfrac}
\end{figure}

Figure~\ref{fig:calibfrac} shows the empirical complementary CDF (CCDF) of the held-out absolute error on the campus under spatial extrapolation with $N=64$. The pooled median errors are similar: $3.1$, $2.8$, and $2.7$~dB for ICC-AIRMap, ICC-AIRMap-GP, and ICC-AIRMap-CA, respectively, compared with $17.2$~dB for the uncalibrated AIRMap prior. The curves separate more clearly in the upper tail, where ICC-AIRMap-CA has fewer large errors: the $95$th-percentile error is $12.7$, $11.4$, and $10.2$~dB, respectively.

\begin{figure}[htbp]
\centering
\includegraphics[width=\linewidth]{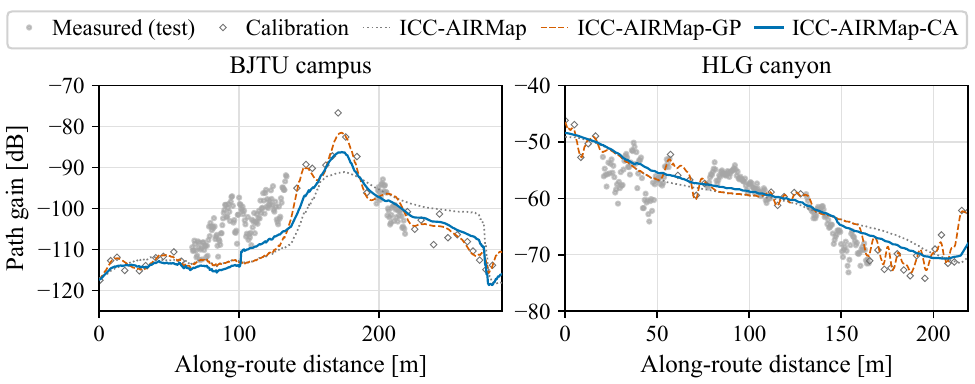}\caption{Along-route path gain under spatial extrapolation on the BJTU campus (left) and in the HLG canyon (right).}
\label{fig:profile}
\end{figure}

Figure~\ref{fig:profile} compares the predicted and measured path gain along one route per site. The global affine calibration preserves the spatial pattern of the AIRMap prior, while ICC-AIRMap-GP introduces
local adjustments around the calibration measurements. On the campus route, these adjustments produce pronounced oscillations. ICC-AIRMap-CA follows the broad variation along both routes, with held-out RMSEs of $8.1$~dB on the campus and $3.1$~dB in the canyon, compared with $9.1$ and $3.4$~dB for ICC-AIRMap and $8.9$ and $3.2$~dB for ICC-AIRMap-GP, respectively. Its prediction is smoother than the measured profile and misses
the peak near $170$~m on the campus route.

The three methods also differ in cost, as summarized in Table~\ref{tab:complexity}. ICC-AIRMap has two parameters, obtained in closed form from~\eqref{eq:affine_solution}, and has the lowest computational cost.
ICC-AIRMap-GP has five hyperparameters and requires an $O(C^{3})$ marginal-likelihood optimization at each deployment, where $C$ is the number of measurements. ICC-AIRMap-CA uses the trained attention model to calibrate the map after a few gradient steps on twelve parameters, followed by a single forward pass. Generating a calibrated $200\times200$ map takes $51.0$, $52.5$, and $56.6$~ms for $C=8$, $32$, and $128$, respectively, compared with $301.3$, $493.0$, and $1197.5$~ms for ICC-AIRMap-GP. The corresponding speed-up increases from
$5.9\times$ to $21.2\times$ over this range. AIRMap inference accounts for approximately $15$~ms of the total
runtime, the deployment-time adaptation for $24$~ms, cross-attention for $10$--$13$~ms, and uncertainty estimation via~\eqref{eq:ca_var} for $2$--$5$~ms.

\begin{table}[t]
\caption{Complexity and runtime of the three calibration methods for a
$200\times200$ map from $C$ measurements.\label{tab:complexity}}
\centering
\renewcommand{\arraystretch}{1.15}
\begin{tabular}{lccc}
\hline
 & ICC-AIRMap & ICC-AIRMap-GP & ICC-AIRMap-CA\\
\hline
Free parameters & $2$ & $5$ & $575{,}390$\\
Cost model & per-deployment fit & per-deployment fit & $12$-parameter adaptation $+$ one forward pass\\
Inference cost & $O(C)$ fit $+\,O(Q)$ & $O(C^{3})$ fit $+\,O(QC)$ &
$O(C^{2})$ adaptation $+\,O(QC)$\\
Runtime, $C{=}8$ & $0.13$~ms & $301.3$~ms & $51.0$~ms\\
Runtime, $C{=}32$ & $0.13$~ms & $493.0$~ms & $52.5$~ms\\
Runtime, $C{=}128$ & $0.13$~ms & $1197.5$~ms & $56.6$~ms\\
Uncertainty & none & closed-form & learned MLP\\
\hline
\end{tabular}
\end{table}

\subsection{Cross-Frequency Generalization}\label{subsec:res_crossfreq}
We evaluate whether a prior generated at $5.9$~GHz can be calibrated using measurements at other carrier frequencies. For a given carrier, the calibration is fitted on a sparse subset of its measurements and evaluated on the held-out remainder.

\begin{figure}[htbp]
\centering
\subfloat[Interpolation]{\includegraphics[height=6.8cm]{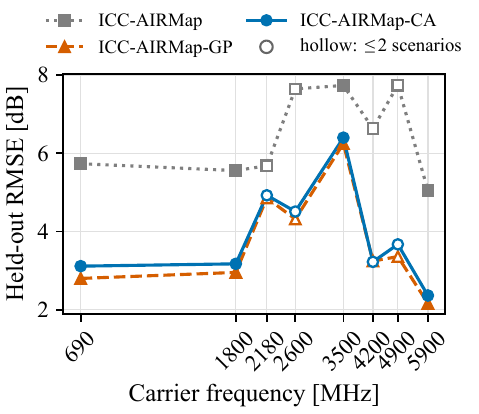}\label{fig:crossfreq_interp}}\hspace{4mm}
\subfloat[Extrapolation]{\includegraphics[height=6.8cm]{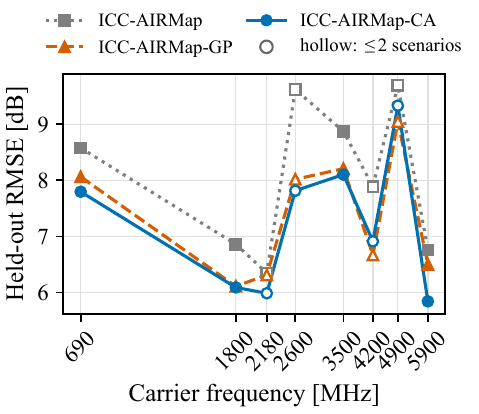}\label{fig:crossfreq_extrap}}
\caption{Cross-frequency calibration of a fixed $5.9$~GHz prior. Held-out RMSE against carrier frequency under (a) interpolation and (b) extrapolation. The prior is generated once at $5.9$~GHz and calibrated from sparse measurements at each carrier. Solid markers denote carriers measured at several sites, hollow markers denote carriers present at only one or two sites.}
\label{fig:crossfreq}
\end{figure}

Figure~\ref{fig:crossfreq} and Table~\ref{tab:crossfreq} show that ICC-AIRMap-GP achieves the lowest held-out RMSE under interpolation at seven of the eight carrier frequencies, while ICC-AIRMap-CA achieves the lowest RMSE under extrapolation at six of them. Averaged over the eight carriers, the reductions relative to ICC-AIRMap are $42.5\%$ for ICC-AIRMap-GP under interpolation and $10.4\%$ for ICC-AIRMap-CA under extrapolation.

The same $5.9$~GHz prior is used at all eight carrier frequencies. At $690$~MHz, ICC-AIRMap-GP achieves an interpolation RMSE of $2.80$~dB after calibration with measurements at that frequency. The available measurement scenarios vary across carriers. Within each carrier, the methods are compared on the same scenarios. These results show that the fixed prior can be calibrated across frequency bands using sparse measurements at the target frequency, without regenerating the prior or retraining the models.

\begin{table}[t]
	\caption{Cross-frequency held-out RMSE (dB) with $N=128$ calibration points, pooled over sites.
		$n$ denotes the number of measured scenarios.
		ICC: ICC-AIRMap; GP: ICC-AIRMap-GP; CA: ICC-AIRMap-CA.
		\label{tab:crossfreq}}
	\centering
\renewcommand{\arraystretch}{1.15}
	\begin{tabular}{lccccccc}
		\hline
		\multirow{2}{*}{Carrier} & \multirow{2}{*}{$n$} & \multicolumn{3}{c}{Interpolation}
		& \multicolumn{3}{c}{Extrapolation}\\
		\cline{3-5}\cline{6-8}
		& & ICC & GP & CA & ICC & GP & CA\\
		\hline
		$690$~MHz  & 4  & 5.73 & 2.80 & 3.11 & 8.58 & 8.06 & 7.80\\
		$1800$~MHz & 8  & 5.56 & 2.95 & 3.17 & 6.86 & 6.11 & 6.09\\
		$2180$~MHz & 1  & 5.68 & 4.85 & 4.92 & 6.35 & 6.31 & 5.99\\
		$2600$~MHz & 2  & 7.64 & 4.32 & 4.51 & 9.62 & 8.02 & 7.81\\
		$3500$~MHz & 11 & 7.73 & 6.24 & 6.40 & 8.87 & 8.21 & 8.10\\
		$4200$~MHz & 1  & 6.63 & 3.24 & 3.22 & 7.89 & 6.67 & 6.91\\
		$4900$~MHz & 1  & 7.74 & 3.36 & 3.67 & 9.70 & 9.05 & 9.33\\
		$5900$~MHz & 8  & 5.05 & 2.16 & 2.36 & 6.76 & 6.50 & 5.84\\
		\hline
	\end{tabular}
\end{table}

\subsection{Reliability of Predictive Uncertainty}\label{subsec:res_uncertainty}

Besides the corrected path-gain estimate, both calibrators provide a spatial uncertainty measure $\sigma^{2}(\mathbf{x})$. We therefore examine whether the predicted uncertainty is empirically calibrated, with particular attention to spatial extrapolation beyond the calibration measurements.

\begin{figure}[htbp]
	\centering
	\subfloat[Interpolation]
	{\includegraphics[height=6.8cm]{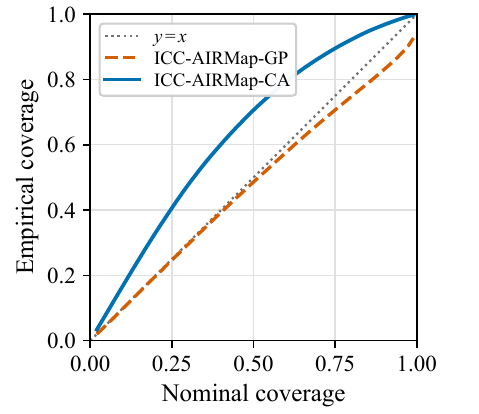}\label{fig:unc_interp}}\hspace{4mm}
	\subfloat[Extrapolation]
	{\includegraphics[height=6.8cm]{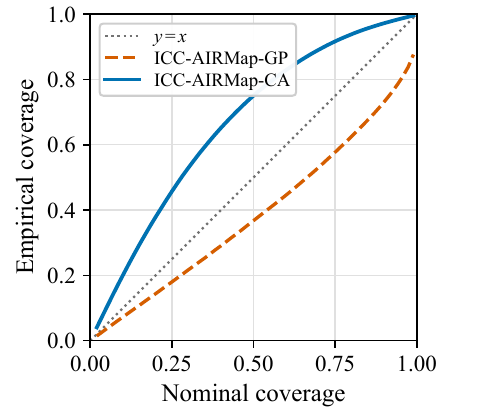}\label{fig:unc_extrap}}
	\caption{Empirical versus nominal coverage of prediction intervals under (a) interpolation and (b) spatial extrapolation.}
	\label{fig:uncertainty}
\end{figure}

For ICC-AIRMap-GP, the uncertainty is given by the predictive variance in~\eqref{eq:postvar}. For ICC-AIRMap-CA, it is given by~\eqref{eq:ca_var}. Under interpolation, the $\pm\sigma$ coverage is $65.0\%$ for ICC-AIRMap-GP and $85.4\%$ for ICC-AIRMap-CA, compared with the nominal $68.3\%$, as shown in Figure~\ref{fig:uncertainty}(a). The standard deviation of the standardized residuals is $1.68$ for ICC-AIRMap-GP and $0.71$ for ICC-AIRMap-CA. The uncertainty of ICC-AIRMap-GP thus underestimates the larger errors, while that of ICC-AIRMap-CA is conservative.

Under spatial extrapolation, the prediction intervals of ICC-AIRMap-GP cover fewer measurements than their nominal levels indicate (Figure~\ref{fig:uncertainty}(b)). Its $\pm\sigma$ and $\pm2\sigma$ coverage rates are $51.6\%$ and $80.5\%$, compared with the nominal $68.3\%$ and $95.4\%$. The corresponding rates for ICC-AIRMap-CA are $88.2\%$ and $98.7\%$, above the nominal values. The standard deviation of the standardized residuals is $2.00$ for ICC-AIRMap-GP and $0.67$ for ICC-AIRMap-CA.

\section{Conclusion}\label{sec:conclusion}
This paper presented ICC-AIRMap, a location-aware, in-context calibration of AI-generated radio maps. Field measurements showed that the simulation-to-reality residual of ray-traced radio maps is spatially correlated rather than a constant offset, and the global affine calibration of prior work cannot represent it. Two calibrations driven by sparse in-context measurements were developed: ICC-AIRMap-GP, a Gaussian-process formulation that estimates the residual in closed form, and ICC-AIRMap-CA, an in-context cross-attention formulation that learns the correction operator across deployments and conditions on the measurements at inference time. Both provide a per-pixel predictive uncertainty. 

On a field-measurement campaign supported by a large-scale ray-traced dataset, both calibrations reduced the held-out error of ICC-AIRMap, with complementary strengths: ICC-AIRMap-GP reduced the interpolation error by up to $47\%$ on the campus and $54\%$ in the urban canyon when measurements were dense, whereas ICC-AIRMap-CA attained the lowest extrapolation error on the campus at most measurement budgets, with prediction intervals that reached their nominal coverage. ICC-AIRMap-GP is more accurate than ICC-AIRMap-CA at test points close to the calibration points, while ICC-AIRMap-CA carries the correction farther from them. Where the residual is correlated over only a few meters, as in the canyon, neither improves on the affine calibration away from the calibration points. ICC-AIRMap-CA requires offline meta-training and has more parameters, but it calibrates a map in less than $60$~ms, up to $21$ times faster than ICC-AIRMap-GP, and is preferable when measurements are sparse and the residual is correlated over long distances. ICC-AIRMap-GP needs no training and is preferable when dense measurements cover the region of interest.

Several directions remain open. The calibration can be extended beyond path gain to channel quantities such as delay and angular spread, whose residuals may exhibit different spatial statistics. Dynamic deployments require the correction to adapt as the environment and traffic conditions change. Another direction is joint calibration of multiple channel quantities within a single in-context model, following recent multi-task formulations for wireless problems~\cite{zecchin2026context, wen2026icwlm}. The uncertainty estimates in Section~\ref{subsec:res_uncertainty} can guide active measurement selection under a limited measurement budget. Finally, experiments across additional sites and cities are needed to assess the cross-environment transferability of the learned correction operator.

\appendices
\section{Uncertainty Estimation in ICC-AIRMap-CA}\label{app:ca_sigma}
The standard deviation $\sigma(\mathbf{x})$ of ICC-AIRMap-CA introduced in Section~\ref{subsec:icl} is given by
\begin{equation}\label{eq:ca_var}
	\sigma(\mathbf{x}) = 0.1 + 0.9\,\mathrm{softplus}\big(g(\mathbf{u}(\mathbf{x}))\big)~\text{dB},
\end{equation}
where $\mathrm{softplus}(z)=\log(1+e^{z})$, $g$ is a multilayer perceptron (MLP), and the feature vector $\mathbf{u}(\mathbf{x})$ contains, for each head $h$, the logarithm of the denominator in~\eqref{eq:nn_weights} and the effective number of calibration points $1/\sum_{i=1}^{N}\big(w_i^h(\mathbf{x})\big)^2$, together with the spread of the residuals $\lambda^{-2}\sum_{i=1}^{N}\bar{w}_i(\mathbf{x})\big(r_i-\bar{r}(\mathbf{x})\big)^{2}$, with $\bar{w}_i(\mathbf{x})=w_i(\mathbf{x})/\lambda$ and $\bar{r}(\mathbf{x})=\sum_{i=1}^{N}\bar{w}_i(\mathbf{x})\,r_i$, the number $N$ of calibration points, and the disagreement $D(\mathbf{x})$ between the heads. Once $(\boldsymbol{\phi},\{\gamma_h\}_{h=1}^{N_h},\boldsymbol{\vartheta}_0)$ are learned, the MLP $g$ in~\eqref{eq:ca_var} is trained on the same deployments by maximizing the Gaussian likelihood of the reference values at the targets $\mathcal{T}_s$.

\bibliographystyle{IEEEtran}
\bibliography{references}

\end{document}